\documentclass[journal=jctcce,manuscript=article,layout=twocolumn]{achemso}

\newif\ifincludeSI
\includeSItrue 

\usepackage{graphicx}
\usepackage{dcolumn}
\usepackage{bm}
\usepackage{graphicx,amsmath}
\usepackage{tikz}
\usepackage[version=4]{mhchem} 
\usetikzlibrary{quantikz}
\usepackage{subfigure}
\usepackage{amsmath}
\usepackage{amssymb}
\usepackage{algpseudocode}
\usepackage{algorithm}
\usepackage{amsthm}

\usepackage{makecell}
\usepackage{dblfloatfix}
\usepackage{placeins}
\usepackage{xurl}
\usepackage{etoolbox}

\usepackage[normalem]{ulem}
\usepackage{graphicx}

\usepackage{graphicx}
\usepackage{xcolor}
\usepackage{dcolumn}
\usepackage{rotating}
\usepackage{makecell}
\usepackage{enumerate} 
\usepackage{bm}
\usepackage{bbm}
\usepackage{amsmath}
\usepackage{amsfonts}
\usepackage[version=4]{mhchem}
\usepackage{tikz}
\usetikzlibrary{quantikz}
\usepackage{ragged2e}
\usepackage{booktabs}
\usepackage{siunitx}
\usepackage{multirow}
\usepackage{tabularx}
\usepackage{circuitikz}
\usetikzlibrary{patterns}
\usetikzlibrary{decorations.markings,  decorations.pathmorphing, decorations.pathreplacing, decorations.shapes, arrows.meta}

\usepackage[hidelinks]{hyperref}

\usepackage{cleveref}
\crefname{equation}{Eq.}{Eqs.}
\Crefname{equation}{Eq.}{Eqs.}
\crefname{figure}{Fig.}{Figs.}
\Crefname{figure}{Fig.}{Figs.}
\crefname{table}{Table}{Tables}
\Crefname{table}{Table}{Tables}
\crefname{section}{Section}{Sections}
\Crefname{section}{Section}{Sections}
\crefname{subsection}{Section}{Sections}
\Crefname{subsection}{Section}{Sections}
\crefname{subsubsection}{Section}{Sections}
\Crefname{subsubsection}{Section}{Sections}
\crefname{theorem}{Theorem}{Theorems}
\Crefname{theorem}{Theorem}{Theorems}
\crefname{claim}{Claim}{Claims}
\Crefname{claim}{Claim}{Claims}
\crefname{algorithm}{Algorithm}{Algorithms}
\Crefname{algorithm}{Algorithm}{Algorithms}
\creflabelformat{equation}{(#2#1#3)}

\usepackage{adjustbox}
\usepackage{xurl}

\newcommand{\ManuscriptTitle}{Spin-Projected Variational Auxiliary-Field Quantum Monte Carlo for Strongly Correlated Molecules}
\title{\ManuscriptTitle}
\author{Yunzhi Li}
\affiliation{Key Laboratory of Theoretical and Computational Photochemistry, Ministry of Education, College of Chemistry, Beijing Normal University, Beijing, 100875, China}
\alsoaffiliation{Institute for Advanced Study, Beijing Normal University, Beijing, 100875, China}
\author{Zibo Wu}
\affiliation{Key Laboratory of Theoretical and Computational Photochemistry, Ministry of Education, College of Chemistry, Beijing Normal University, Beijing, 100875, China}
\alsoaffiliation{Institute for Advanced Study, Beijing Normal University, Beijing, 100875, China}
\author{Bohan Zhang}
\affiliation{Key Laboratory of Theoretical and Computational Photochemistry, Ministry of Education, College of Chemistry, Beijing Normal University, Beijing, 100875, China}
\alsoaffiliation{Institute for Advanced Study, Beijing Normal University, Beijing, 100875, China}
\author{Zhi-Yu Xiao}
\affiliation{Institute of Physics, Chinese Academy of Sciences, P.O. Box 603, Beijing 100190, China}
\author{Zixiang Lu}
\affiliation{University of Illinois Urbana-Champaign, Champaign, IL, USA}
\author{Wei-Hai Fang}
\affiliation{Key Laboratory of Theoretical and Computational Photochemistry, Ministry of Education, College of Chemistry, Beijing Normal University, Beijing, 100875, China}
\alsoaffiliation{Institute for Advanced Study, Beijing Normal University, Beijing, 100875, China}
\author{Zhendong Li}
\email{zhendongli@bnu.edu.cn}
\affiliation{Key Laboratory of Theoretical and Computational Photochemistry, Ministry of Education, College of Chemistry, Beijing Normal University, Beijing, 100875, China}
\alsoaffiliation{Institute for Advanced Study, Beijing Normal University, Beijing, 100875, China}

\makeatletter
\newcommand*{\partbib@auxsuffix}[1]{%
  \if@filesw
    \immediate\write\@auxout{\string\gdef\string\@extra@binfo{#1}}%
  \fi
}
\newenvironment{referencepart}[1]{%
  \global\let\partbib@keys\@empty
  \def\@extra@b@citeb{#1}%
  \def\mcitetrackID{main#1}%
  \let\mcitebibtrackID\mcitetrackID
  \partbib@auxsuffix{#1}%
}{\partbib@auxsuffix{}}
\AddToHook{cmd/@mcitewritecurkeytoaux/after}{\listxadd\partbib@keys{\@mcitecurkey}}

\newcommand*{\partbib@readitem}{%
  \begingroup
  \@makeother\#\@makeother\%
  \partbib@store}
\long\def\partbib@store[#1]#2#3\EndOfBibitem{%
  \endgroup
  \csedef{partbib@entry@#2}{\unexpanded{\bibitem[#1]{#2}#3\EndOfBibitem}}}
\newcommand*{\partbib@select}[1]{%
  \ifcsdef{partbib@entry@#1}
    {\appto\partbib@items{\csuse{partbib@entry@#1}}}{}}

\NewEnvironmentCopy{partbiblist}{mcitethebibliography}

\newcommand*{\PrintSIReferences}{\@input@{\jobname.bbl}}
\makeatother

\begin{document}

\begin{referencepart}{}
\ifincludeSI
  \renewcommand{\addcontentsline}[3]{}
\fi

\begin{tocentry}

\includegraphics[width=\textwidth]{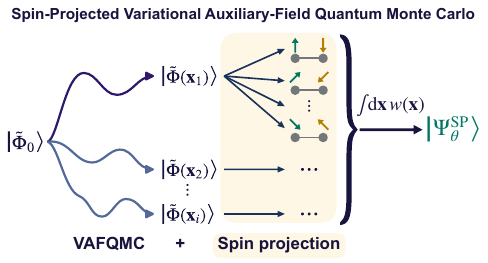}





\end{tocentry}


\begin{abstract} 
Low-lying states of different total spin can be nearly degenerate in strongly correlated molecules, which makes total-spin symmetry important for accurately describing the electronic structure of such systems.
By exploiting the feature of imaginary-time evolution, the recently developed variational auxiliary-field quantum Monte Carlo (VAFQMC) method provides a new way of representing the wavefunction compactly, but it does not enforce total-spin symmetry by construction.
In this work, we introduce spin-projected VAFQMC (SP-VAFQMC) by applying a spin projector to the VAFQMC ansatz, eliminating spin contamination while retaining the ansatz's expressive power.
After being simplified by restricting the propagated determinants to unrestricted Hartree--Fock form and evaluating the angular integral exactly with a finite set of quadrature nodes, spin projection incurs only modest computational overhead.
Across all the systems tested here, SP-VAFQMC uses only half as many parameters as unprojected VAFQMC yet yields consistently lower variational energies and achieves chemical accuracy for the small systems.
A comparison of the natural orbital occupations for the binuclear iron-sulfur cluster also shows an improvement in wavefunction accuracy.
For the challenging mixed-valence iron-sulfur cubane, SP-VAFQMC achieves accuracy comparable to or better than that of UCCSDT across all three spin isomers, while reducing the parameter count by over an order of magnitude.
The spin projection framework established in the present work can be applied more generally to variants of VAFQMC to enforce total-spin symmetry in strongly correlated molecules of chemical interest.
\end{abstract}
\maketitle

\section{Introduction}


The accurate description of the low-lying electronic states of a molecule is essential for the prediction of its reactivity and magnetism\cite{zhai2023protonation,mejutozaera2022cubanes}.
However, in strongly correlated molecules such as polynuclear transition-metal complexes, such a description can be challenging as several valence configurations can contribute appreciably to each state, and different couplings of the unpaired electrons can give rise to closely spaced spin multiplets\cite{sharma2014low,Li2017LMO,li2019electronic,li2019electronic2,cho2019stimulated}.
In particular, the total-spin symmetry serves as a central organizing principle for describing the low-lying electronic states.
It distinguishes near-degenerate multiplets of different total spin, ensures their mutual orthogonality, and constrains the matrix elements of observables.


There are several alternative ways to enforce the total-spin symmetry in electronic-structure methods, one of which is to project a wave function onto the desired spin sector.
The simplest example is the spin-projected Hartree--Fock method, in which the projector acts on a single broken-symmetry determinant\cite{lowdin1955projected,jimenezhoyos2012projected}.
Li and Chan extended this idea to a correlated wave function by projecting a matrix product state (MPS) with fixed particle number and spin projection $M$ onto a target total spin $S$\cite{Li2017LMO}.
They optimized the tensors of the underlying state by minimizing the energy of the resulting spin-projected MPS (SP-MPS).
Increasing the bond dimension provides a systematic way to improve this ansatz, although the bond dimensions needed for an accurate MPS description of highly entangled electronic states can be large\cite{Li2025EMO,zhai2026classical,berry2025rapid}.
Therefore, a more compact wave function representation that preserves total-spin symmetry still deserves exploration.

An alternative representation for the ground state wavefunction comes from auxiliary-field quantum Monte Carlo (AFQMC), which obtains the ground state through the imaginary-time evolution of a reference determinant\cite{zhang1995constrained,zhang1997constrained,zhang2003phasefree,lee2022twenty,malone2023ipie}.
The propagated state in AFQMC is expressed as a high-dimensional integral over nonorthogonal Slater determinants, one for each auxiliary-field path\cite{motta2018ab}.
Inspired by this formulation, the recently developed variational AFQMC (VAFQMC) method parameterizes the operators and time steps which are fixed in AFQMC\cite{sorella2023systematically,chen2023hybrid,levy2024automatic}, thereby defining a variational ansatz that can be optimized using techniques from variational Monte Carlo (VMC).
By exploiting the feature of imaginary-time evolution, 
VAFQMC captures dynamic electron correlation in an efficient way, 
achieving high accuracy with only a few time steps. 
Chen et al.\ obtained accurate ground-state energies for both weakly and strongly correlated molecular systems, with only three time slices in their variational ansatz and a short subsequent free projection where needed\cite{chen2023hybrid}.
Besides molecules, VAFQMC can also be applied to lattice models such as the Hubbard model\cite{sorella2023systematically,levy2024automatic}.
However, in the cases above, VAFQMC does not preserve the total-spin symmetry by construction. 


In this work, we introduce spin-projected VAFQMC (SP-VAFQMC) for molecular systems to eliminate the spin contamination while retaining the expressibility of VAFQMC. 
In the spirit of spin-projected matrix product states\cite{Li2017LMO}, we apply a total-spin projector to the full superposition of the propagated determinants in VAFQMC and optimize the energy of the resulting spin eigenstate.
To reduce the computational cost, we constrain the propagated determinants to have unrestricted Hartree--Fock (UHF) form, in order that the integration in each projected matrix element can be reduced from a triple integral to a single one.
The remaining integral can be evaluated exactly as a weighted sum over a small number of quadrature nodes.
Together, these simplifications allow us to incorporate spin projection into the variational optimization of VAFQMC at only modest additional cost.

We benchmark SP-VAFQMC against conventional unprojected VAFQMC on typical strongly correlated systems that are challenging for the latter, including stretched \ce{N2}\cite{chan2004state},
the CAS(30e,20o) model of the diferric dimer \ce{[Fe2S2(SCH3)4]^2-}\cite{Li2017LMO,huang2024gpu,jiang2024ipie}, denoted by \mbox{[2Fe-2S]},
and the CAS(54e,36o) model of the mixed-valence cubane \ce{[Fe4S4(SCH3)4]^2-}\cite{sharma2014low,Li2017LMO,agarawal2026spin}, denoted by \mbox{[4Fe-4S]}.
At the same propagation depth and number of auxiliary fields, the projected ansatz uses roughly half as many parameters,
but gives consistently lower variational energies as well as more accurate wavefunctions and eliminates the spin contamination.
These results show that the spin projection changes the variational landscape of the VAFQMC ansatz and turns it into a more compact and accurate representation for describing the strongly correlated electrons of chemical interest.
As a side remark, the variational results for the three different spin isomers of [4Fe-4S] can be further improved by combining phaseless AFQMC through stochastic constraint\cite{xiao2025implementing}.

\section{Theory and Methods}
\label{sec:theory}

\subsection{Variational Auxiliary-Field Quantum Monte Carlo}


The central task of electronic structure methods is to solve the electronic Schr\"odinger equation, which in second quantization reads:
\begin{align}
    \hat{H}|\Psi\rangle = E|\Psi\rangle, \label{eq:se}
\end{align}
where
\begin{align}
    \hat{H} = \sum_{pq}h_{pq}\hat{a}_p^{\dagger}\hat{a}_q + \frac{1}{4} \sum_{pqrs}\langle pq \| rs \rangle
    \hat{a}_{p}^{\dagger}\hat{a}_q^{\dagger} \hat{a}_s\hat{a}_r\label{eq:ham}
\end{align}
is the ab initio Hamiltonian for molecular systems
with $\hat{a}_p^{(\dagger)}$ being the fermionic annihilation (creation) operator for the $p$-th spin-orbital, and $h_{pq}$ and $\langle pq\|rs\rangle$ being one-electron and antisymmetrized two-electron integrals, respectively.

To obtain the ground state \mbox{$|\Psi_{\rm gs}\rangle$}, an alternative way is by projecting from an initial state \mbox{$|\Phi_0\rangle$}, which is not orthogonal to \mbox{$|\Psi_{\rm gs}\rangle$}, through imaginary-time propagation:
\begin{align}
    |\Psi_{\rm gs}\rangle = \lim_{\tau\to\infty} e^{-\tau\hat H}|\Phi_0\rangle. \label{eq:imag-time-propagate}
\end{align}
Through time discretization, Trotter decomposition\cite{trotter1959product,suzuki1976relationship} and the Hubbard--Stratonovich (HS) transformation\cite{stratonovich1957method,hubbard1959calculation}, the AFQMC representation of the propagated state reads\cite{motta2018ab}:
\begin{align}
    & e^{-\tau\hat H}|\Phi_0\rangle \approx \int \mathrm{d}\bm{x}_1 \mathrm{d}\bm{x}_2 ... \mathrm{d}\bm{x}_{N_t}
    \left[\frac{\prod_{l=1}^{N_t} e^{-\frac{1}{2}|\bm{x}_l|^2}}{(2\pi)^{\frac{N_t N_\gamma}{2}}}\right] \nonumber\\
    & \quad \left[ \prod_{l=1}^{N_t} e^{-t\hat T/2}e^{\sqrt{-t}\sum_{\gamma=1}^{N_\gamma}
    x_{l\gamma} \hat{L}_\gamma}e^{-t\hat T/2} \right]|\Phi_0\rangle ,  \label{eq:wf-afqmc}
\end{align}
where $\bm{x}_l$ denotes the $N_\gamma$-dimensional auxiliary-field vector at the $l$-th time slice, $t = \tau/N_t$ is the length of a single time slice, and $\hat{T}$ and $\hat{L}_\gamma$'s are one-body operators that satisfy
\begin{align*}
    \hat{H} = \hat{T} + \frac{1}{2} \sum_{\gamma=1}^{N_\gamma} \hat{L}_\gamma^2,
\end{align*}
which can be obtained by methods such as a modified Cholesky decomposition\cite{koch2003reduced,shi2021recent}.
For each auxiliary-field path $\bm{x}\equiv(\bm{x}_1,\bm{x}_2,...,\bm{x}_{N_t})$, the propagator is a product of exponentials of one-body operators. 
Hence according to Thouless' theorem\cite{thouless1960stability}, if $|\Phi_0\rangle$ is a Slater determinant, each path produces another, generally unnormalized, Slater determinant, which can be represented compactly by its occupied-orbital coefficient matrix.
Therefore, the $(N_\gamma N_t)$-dimensional integral in \cref{eq:wf-afqmc} can be evaluated stochastically by sampling the auxiliary fields one time slice at a time and forming a weighted sum of the Slater determinants obtained after the final time slice.

Inspired by the form of \cref{eq:wf-afqmc}, the VAFQMC ansatz\cite{sorella2023systematically,chen2023hybrid} is introduced by treating the one-body propagators and time steps, which are set as constants or determined by the Hamiltonian in AFQMC, as variational parameters,
\begin{align}
    & |\Psi^{\rm VAFQMC}_\theta \rangle \propto \int \mathrm{d}\bm{x}_1 \mathrm{d}\bm{x}_2 ... \mathrm{d}\bm{x}_{N_t}
    \left[\prod_{l=1}^{N_t} e^{-\frac{1}{2}|\bm{x}_l|^2}\right] \nonumber\\
    & \quad \left[ \prod_{l=1}^{N_t} e^{-\tilde{t}_l \tilde{T}_l}e^{\sqrt{-\tilde{s}_l}\sum_{\gamma=1}^{N_\gamma}
    x_{l\gamma} \tilde{L}_{l\gamma}} \right] e^{-\tilde{t}_0 \tilde{T}_0} |\tilde{\Phi}_0\rangle \nonumber\\
    & \equiv \int d\bm{x} \, w(\bm{x}) \, |\tilde{\Phi}(\bm{x})\rangle,  \label{eq:wf-vafqmc}
\end{align}
where 
\begin{align*}
    |\tilde{\Phi}(\bm{x})\rangle \equiv \left[ \prod_{l=1}^{N_t} e^{-\tilde{t}_l \tilde{T}_l}e^{\sqrt{-\tilde{s}_l}\sum_{\gamma=1}^{N_\gamma}
    x_{l\gamma} \tilde{L}_{l\gamma}} \right] e^{-\tilde{t}_0 \tilde{T}_0} |\tilde{\Phi}_0\rangle
\end{align*}
is the determinant state for the auxiliary-field path $\bm{x}$ and $w(\bm{x})\equiv \prod_{l=1}^{N_t} e^{-\frac{1}{2}|\bm{x}_l|^2}$ is the corresponding weight.
The variational parameters $\theta$ include $\{\tilde{t}_l,\;\tilde{s}_l\}$ and the matrix elements of the one-body operators $\tilde T_l$ and $\tilde L_{l\gamma}$\cite{chen2023hybrid}.
Optimizing the propagators allows the use of only a few variational time slices, typically no more than five\cite{chen2023hybrid,levy2024automatic,xiao2025implementing}, to achieve high accuracy.
Unlike in AFQMC, where the number of auxiliary fields \(N_\gamma\) is determined by the number of Cholesky vectors obtained by decomposing the two-electron integrals, in VAFQMC it can be set independently to a desired value for constructing the variational ansatz.
In this work, we use a single slice ($N_t=1$) and choose $N_\gamma=100$ auxiliary fields following previous works\cite{chen2023hybrid,xiao2025implementing}.

The optimization follows the variational principle, where the energy expectation is given by
\begin{align}
    & E_\theta
    = \frac{\langle\Psi^{\rm VAFQMC}_\theta|\hat H|\Psi^{\rm VAFQMC}_\theta\rangle}
            {\langle\Psi^{\rm VAFQMC}_\theta|\Psi^{\rm VAFQMC}_\theta\rangle} \nonumber\\
    & = \frac{\int\mathrm d\bm{x}\,\mathrm d\bm{x}'\, w(\bm{x}) w(\bm{x}') 
      \langle\tilde{\Phi}(\bm{x})|
      \hat H|\tilde{\Phi}(\bm{x}')\rangle}
     {\int\mathrm d\bm{x}\,\mathrm d\bm{x}'\, w(\bm{x}) w(\bm{x}') 
      \langle\tilde{\Phi}(\bm{x})|\tilde{\Phi}(\bm{x}')\rangle}.
    \label{eq:E-VAFQMC}
\end{align}
However, in contrast to conventional VMC, \mbox{\cref{eq:E-VAFQMC}} cannot be written as an expectation of a local energy which can be directly evaluated.
Instead, one needs to estimate both the numerator and denominator to obtain an energy estimation.
Following Refs. \cite{sorella2023systematically,chen2023hybrid}, we use $\mathcal D(\bm x,\bm x')= \bigl|w(\bm{x}) w(\bm{x}')\langle\tilde{\Phi}(\bm{x})|\tilde{\Phi} (\bm{x}')\rangle\bigr|$ as the probability weight to sample over the auxiliary field pair $(\bm x,\bm x')$, writing $E_\theta$ as:
\begin{align}
    E_\theta
    & = \frac{\int\mathrm d\bm x\,\mathrm d\bm x'\,
      \mathcal D(\bm x,\bm x')\mathcal E(\bm x,\bm x')
      \mathcal S(\bm x,\bm x')}
     {\int\mathrm d\bm x\,\mathrm d\bm x'\,
      \mathcal D(\bm x,\bm x')\mathcal S(\bm x,\bm x')} \nonumber\\
    & = \frac{\langle\mathcal E(\bm x,\bm x')\mathcal S(\bm x,\bm x')\rangle_{(\bm x,\bm x')\sim\mathcal D(\bm x,\bm x')}}
           {\langle\mathcal S(\bm x,\bm x')\rangle_{(\bm x,\bm x')\sim\mathcal D(\bm x,\bm x')}},
\end{align}
where 
\begin{align*}
    \mathcal S(\mathbf x,\mathbf x')=
    \frac{w(\bm{x}) w(\bm{x}')\langle\tilde{\Phi}(\bm{x})|\tilde{\Phi} (\bm{x}')\rangle}
    {\bigl|w(\bm{x}) w(\bm{x}')\langle\tilde{\Phi}(\bm{x})|\tilde{\Phi} (\bm{x}')\rangle\bigr|}
\end{align*}
is the phase of the overlap, and
\begin{align*}
    \mathcal E(\mathbf x,\mathbf x')=
    \frac{\langle\tilde{\Phi}(\bm{x})|\hat{H}|\tilde{\Phi} (\bm{x}')\rangle}
    {\langle\tilde{\Phi}(\bm{x})|\tilde{\Phi} (\bm{x}')\rangle}
\end{align*}
is called the local energy in VAFQMC.
Moreover, for numerical stability, a penalty on the denominator \mbox{$S_\theta \equiv \langle\mathcal S(\bm x,\bm x')\rangle_{(\bm x,\bm x')\sim\mathcal D(\bm x,\bm x')}$} is introduced to prevent it from becoming too small during the optimization.
Therefore, the final loss function to be minimized reads\cite{chen2023hybrid}:
\begin{align}
    L_\theta = E_\theta+\lambda\bigl(\max\{B-S_\theta,0\}\bigr)^2,
\end{align}
where $\lambda$ and $B$ are the hyperparameters controlling the strength and location of the sign constraint. In this work, we set the threshold to $B=0.7$ and the penalty strength to $\lambda=1$ in atomic units following previous works\cite{chen2023hybrid}.

\begin{table*}[htbp]
    \centering
    \caption{
        Comparison of VAFQMC[R(O)HF], VAFQMC[UHF], and VAFQMC[GHF] ansätze. The matrices of \(\tilde T_l\) and \(\tilde L_{l\gamma}\) are given in the full spin-orbital basis \((\chi_1\alpha,\ldots,\chi_K\alpha,\chi_1\beta,\ldots,\chi_K\beta)\), where \(\{\chi_p\}\) is the common spatial basis and $K$ is the spatial basis size. The operators \(\hat N\), \(\hat S_z\), and \(\hat S^2\) denote electron number, the \(z\) component of total spin, and total spin squared, respectively.
    }
    \label{tab:vafqmc-types}
    \small
    \setlength{\tabcolsep}{5pt}
    \renewcommand{\arraystretch}{1.5}
    \begin{tabular}{lccc}
        \toprule
           & VAFQMC[R(O)HF] & VAFQMC[UHF] & VAFQMC[GHF] \\
        \midrule
        $|\tilde{\Phi}_0\rangle$ & R(O)HF-type determinant & UHF-type determinant & GHF-type determinant\\
        \makecell[cl]{Block structures of\\matrices of $\tilde T_l$, $\tilde L_{l\gamma}$}
        & $\begin{pmatrix}
            \mathbf A & \mathbf 0 \\
            \mathbf 0 & \mathbf A
          \end{pmatrix}$
        & $\begin{pmatrix}
            \mathbf A_\alpha & \mathbf 0 \\
            \mathbf 0 & \mathbf A_\beta
          \end{pmatrix}$
        & $\begin{pmatrix}
            \mathbf A_{\alpha\alpha} & \mathbf A_{\alpha\beta} \\
            \mathbf A_{\beta\alpha} & \mathbf A_{\beta\beta}
          \end{pmatrix}$ \\
        Parameter count
        & $\sim N_t N_\gamma K^2$ & $\sim 2N_t N_\gamma K^2$ & $\sim 4N_t N_\gamma K^2$ \\
        Conserved quantities
        & $\hat N,\ \hat S_z,\ \hat S^2$
        & $\hat N,\ \hat S_z$
        & $\hat N$ \\
        \bottomrule
    \end{tabular}
\end{table*}

The VAFQMC ansatz can be classified as VAFQMC[RHF] (or VAFQMC[ROHF] for open shells), VAFQMC[UHF], and VAFQMC[GHF] according to the spin structure of the propagated determinants \(|\tilde\Phi(\boldsymbol{x})\rangle\), where a detailed comparison including the corresponding constraints on \(|\tilde{\Phi}_0\rangle\), \(\tilde T_l\), and \(\tilde L_{l\gamma}\) is summarized in \cref{tab:vafqmc-types}.
At fixed \(N_t\) and \(N_\gamma\), 
the variational spaces are nested from VAFQMC[R(O)HF] through VAFQMC[UHF] to VAFQMC[GHF], so the minimum attainable energy usually decreases along this sequence.
Therefore, although VAFQMC[R(O)HF] preserves the total spin, such a type usually gives bad variational energy estimation,
while VAFQMC[GHF] gives the lowest variational energy at the price of breaking the symmetry of both total spin and spin projection.

To complement the variational calculations, one can use the optimized VAFQMC wave functions as trial states in phaseless AFQMC\cite{zhang2003phasefree,xiao2025implementing}, denoted by AFQMC/VAFQMC in this work, where the auxiliary-field paths are sampled during the imaginary-time propagation. However, although the resulting energy is usually lower than the trial-state energy, it should be emphasized that the phaseless mixed estimator provides no variational upper bound on the exact ground-state energy\cite{motta2018ab,xiao2025implementing,lee2020benzene,sukurma2023benchmark}.
Besides, depending on the systems, the estimate may also be sensitive to the imaginary-time step and the sample count for the trial\cite{sukurma2024large,xiao2025implementing},
which request more careful and systematic study that is beyond the scope of the present work.
Therefore, we use AFQMC only as a supplementary energy calculation in this work.

\subsection{Spin projection}


To obtain an eigenfunction of $\hat S^2$ while retaining the flexibility of VAFQMC[UHF] or VAFQMC[GHF],
we apply the spin projector \(\mathcal P^S_{M,M}\) to the VAFQMC state and thereby select the component with total spin $S$ and spin projection $M$,
\begin{align}
    |\Psi_\theta^{\mathrm{SP}}\rangle
    = \mathcal P^S_{M,M}|\Psi_\theta^{\mathrm{VAFQMC}}\rangle,
    \label{eq:wf-spvafqmc}
\end{align}
which defines the spin-projected VAFQMC (SP-VAFQMC) ansatz.
We write \(\mathcal P^S_{M,M}\) as a product of three operators:
\begin{align}
    \mathcal P^S_{M,M} &= \mathcal P_M \hat P^S_{M,M} \mathcal P_{M},
    \label{eq:sp-projector}
\end{align}
with factors defined by
\begin{align*}
    \mathcal P_M = & \frac{1}{2\pi}\int_0^{2\pi}\mathrm d\gamma\,
    e^{iM\gamma}e^{-i\gamma\hat S_z}, \\
    \hat P^S_{M,M'} & = \frac{2S+1}{2}\int_0^\pi\!\mathrm d\beta\,\sin\beta\, d^S_{M,M'}(\beta)e^{-i\beta\hat S_y} \\
    & \equiv \int_0^\pi\!\mathrm d\beta\, w^{\rm rot}(\beta) \, e^{-i\beta\hat S_y},
\end{align*}
where $\hat S_x$, $\hat S_y$, and $\hat S_z$ are the Cartesian components of the total spin operator and $d^S_{M,M'}(\beta)=\langle SM|{e}^{-i\beta\hat S_y}|SM'\rangle$ is a Wigner $d$-matrix element.
We collect the angular factors in the continuous rotation weight $w^{\rm rot}(\beta)\equiv (2S+1)\sin\beta\,d^S_{M,M'}(\beta)/2$.
Here \(\mathcal P_M\) projects onto the subspace with spin projection \(M\) while \(\hat P^S_{M,M'}\) selects the contribution with total spin \(S\) for a bra and ket with spin projections \(M\) and \(M'\), respectively\cite{Li2017LMO}.

Since \(\mathcal P^S_{M,M}\) is a Hermitian projector and commutes with the spin-free Hamiltonian\cite{jimenezhoyos2012projected},
\begin{align*}
    (\mathcal P^S_{M,M})^2 = \mathcal P^S_{M,M}, \quad \mathcal P^S_{M,M}\hat{H} = \hat{H}\mathcal P^S_{M,M},
\end{align*}
we need only apply the projector to the ket when evaluating the Hamiltonian and overlap matrix elements. 
The energy can therefore be estimated as in unprojected VAFQMC by sampling pairs of auxiliary-field paths $(\bm x,\bm x')$,
\begin{align}
    & E_\theta^{\rm SP}
    = \frac{\langle\Psi^{\rm SP}_\theta|\hat H|\Psi^{\rm SP}_\theta\rangle}
            {\langle\Psi^{\rm SP}_\theta|\Psi^{\rm SP}_\theta\rangle} \nonumber\\
    & = \frac{\int\mathrm d\bm{x}\,\mathrm d\bm{x}'\, w(\bm{x}) w(\bm{x}') \langle\tilde{\Phi}(\bm{x})|
      \hat H \mathcal P^S_{M,M}|\tilde{\Phi}(\bm{x}^{\prime})\rangle}
     {\int\mathrm d\bm{x}\,\mathrm d\bm{x}'\, w(\bm{x}) w(\bm{x}')
      \langle\tilde{\Phi}(\bm{x})|\mathcal P^S_{M,M}|\tilde{\Phi}(\bm{x}^{\prime})\rangle} \nonumber\\
    & = \frac{\langle\mathcal E_{\rm SP}(\bm x,\bm x')\mathcal S_{\rm SP}(\bm x,\bm x')\rangle_{(\bm x,\bm x')\sim\mathcal D_{\rm SP}(\bm x,\bm x')}}
           {\langle\mathcal S_{\rm SP}(\bm x,\bm x')\rangle_{(\bm x,\bm x')\sim\mathcal D_{\rm SP}(\bm x,\bm x')}},
    \label{eq:E-SP-VAFQMC}
\end{align}
where the unnormalized sampling weight and, on its support, the overlap phase and local energy are
\begin{align*}
    \mathcal D_{\rm SP}(\bm x,\bm x') &= \bigl|w(\bm x)w(\bm x')\langle\tilde\Phi(\bm x)|\mathcal P^S_{M,M}|\tilde\Phi(\bm x')\rangle\bigr|, \\
    \mathcal S_{\rm SP}(\bm x,\bm x') &= \frac
        {w(\bm x)w(\bm x')\langle\tilde\Phi(\bm x)|\mathcal P^S_{M,M}|\tilde\Phi(\bm x')\rangle}
        {\bigl|w(\bm x)w(\bm x')\langle\tilde\Phi(\bm x)|\mathcal P^S_{M,M}|\tilde\Phi(\bm x')\rangle\bigr|}, \\
    \mathcal E_{\rm SP}(\bm x,\bm x') &= \frac
        {\langle\tilde\Phi(\bm x)|\hat H\mathcal P^S_{M,M}|\tilde\Phi(\bm x')\rangle}
        {\langle\tilde\Phi(\bm x)|\mathcal P^S_{M,M}|\tilde\Phi(\bm x')\rangle}.
\end{align*}

In this work, we apply spin projection to VAFQMC[UHF], so each path gives a UHF determinant $|\tilde\Phi(\bm x)\rangle$, where the spin projection $M=(N_\alpha-N_\beta)/2$ is fixed by the reference and preserved by the variational one-body propagators.
Therefore, the fixed-$M$ bra and ket in \cref{eq:E-SP-VAFQMC} absorb the outer $\mathcal P_M$'s, leaving only a single integral over $\beta$ for either matrix element,
\begin{align}
    &\langle\tilde\Phi(\bm x)|\hat O\mathcal P^S_{M,M}|\tilde\Phi(\bm x')\rangle \nonumber\\
    =&\langle\tilde\Phi(\bm x)|\hat O\mathcal P_M\hat P^S_{M,M}\mathcal P_M|\tilde\Phi(\bm x')\rangle \nonumber\\
    =&\langle\tilde\Phi(\bm x)|\hat O\hat P^S_{M,M}|\tilde\Phi(\bm x')\rangle \nonumber\\
    =&\int_0^\pi\!\mathrm d\beta\,w^{\rm rot}(\beta) \,\langle\tilde\Phi(\bm x)|\hat O e^{-i\beta\hat S_y}|\tilde\Phi(\bm x')\rangle \nonumber\\
    =&\int_0^\pi\!\mathrm d\beta\,w^{\rm rot}(\beta) \,\langle\tilde\Phi(\bm x)|\hat O |\tilde\Phi^{\rm rot}_\beta(\bm x')\rangle,
    \label{eq:PhiSP-int}
\end{align}
where $\hat O = \hat I$ or $\hat H$ corresponds to overlap and Hamiltonian matrix elements respectively, and either satisfies $[\hat O,\mathcal P_M]=0$.
Since $\hat S_y$ is a one-body operator, the rotated ket $|\tilde\Phi^{\rm rot}_\beta(\bm x)\rangle\equiv e^{-i\beta\hat S_y}|\tilde\Phi(\bm x)\rangle$ remains a Slater determinant. 
The integral in \cref{eq:PhiSP-int} can be exactly evaluated with finite summation on grids, which for $M=S$ reduces to the Gauss--Jacobi scheme\cite{NIST-DLMF}:
\begin{align}
    &\langle\tilde\Phi(\bm x)|\hat O\mathcal P^S_{M,M}|\tilde\Phi(\bm x')\rangle \nonumber\\
    &\quad = \sum_{g=1}^{N_g} w_g^{\rm rot}
    \langle\tilde\Phi(\bm x)|\hat O|\tilde\Phi^{\rm rot}_{\beta_g}(\bm x')\rangle,
    \label{eq:sp-rotation-sums}
\end{align}
where the number of grid points is $N_g = \lceil(S_{\max}-S+1)/2\rceil$ with $S_{\max}=\min(N,2K-N)/2$ being the maximum possible total spin for $N$ electrons in $K$ spatial orbitals.
The grid and weights are given by
\begin{align*}
    \beta_g &= \arccos z_g, \\
    w_g^{\rm rot} 
    & = \frac{2^{S}(2S+1)}{(1-z_g^2)(1+z_g)^S\bigl[(P_{N_g}^{(0,2S)})'(z_g)\bigr]^2}, 
\end{align*}
with $z_g$ being the $g$-th root of the degree-$N_g$ Jacobi polynomial $P_{N_g}^{(0,2S)}(z)$ with parameters $(0,2S)$, normalized to one at $z=1$.
As a technical remark, the evaluation of the rotated overlaps in \cref{eq:sp-rotation-sums} can be accelerated by the Schur complement reduction\cite{che2026importancereweighted}, which exploits the spin-block structure of the rotated overlap matrices to reduce the evaluation of large determinants to that of smaller ones. 

Besides the deterministic quadrature used here for spin projection, an alternative approach based on Euler-angle sampling can be found in an independent study reported in Ref.~\citenum{lu2026euler}.


\section{Results}
\label{sec:results}


We implemented both VAFQMC (based on the HAFQMC code\bibnote{Yixiao Chen, HAFQMC, \url{https://github.com/y1xiaoc/hafqmc}.}) and SP-VAFQMC in the open-source \textsc{PyNQS}\cite{wu2025hybrid,pynqs_github} package based on 
PyTorch\cite{paszke2019pytorch}, where all the numerical tests in this work are performed.
To highlight the variational advantage of SP-VAFQMC[UHF] here, we compare it with the most flexible parameterization of unprojected VAFQMC, VAFQMC[GHF], on all the systems below.
With fixed $N_t=1$ and $N_\gamma=100$ for both, SP-VAFQMC[UHF] here takes only half as many variational parameters as unprojected VAFQMC[GHF]. 
To make the comparison less dependent on the choice of optimizer, we optimized each ansatz with Muon\cite{jordan2024muon} and AdaBelief\cite{zhuang2020adabelief} in separate runs.

\subsection{Benchmarks on small systems}

\begin{figure*}[htpb]
    \centering
    \includegraphics[width=0.8\linewidth]{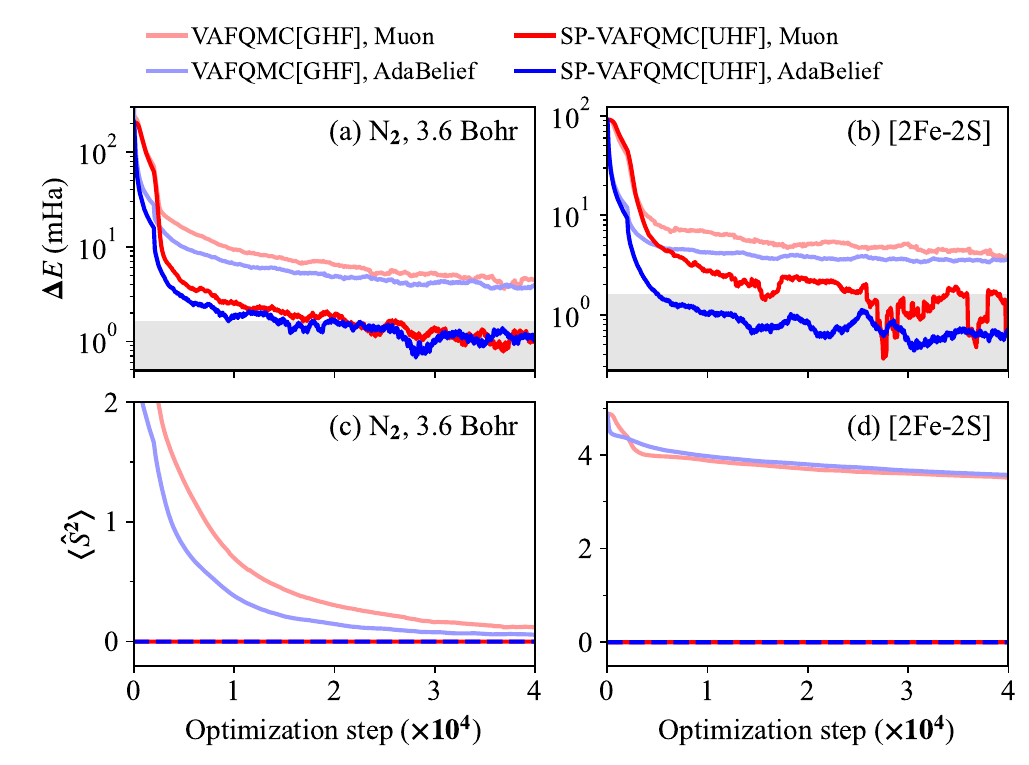}
    \caption{
    Energy and spin during optimization of \ce{N2} at 3.6 Bohr and the [2Fe-2S] cluster with Muon and AdaBelief.
    (a) and (b) show the energy error, where the reference energies are $-108.998052$~Ha (DMRG\cite{chan2004state}) for \ce{N2} and $-116.605609$~Ha (FCI) for [2Fe-2S].
    Shading marks errors within the chemical accuracy threshold of 1 kcal/mol.
    (c) and (d) show the squared total spin $\langle\hat S^2\rangle$.
    Both the energy and spin results are averaged over a rolling window of 2000 optimization steps for ease of visibility.
    }
    \label{fig:n2-fe2s2-optimization}
\end{figure*}

We first test the improvement by spin projection on two small systems, the stretched \ce{N2} with the cc-pVDZ basis set\cite{dunning1989correlationconsistent} and the active-space model of the antiferromagnetically coupled [2Fe-2S] cluster\cite{Li2017LMO}.
The ground states for both of the systems are singlets. 
These two systems are both challenging cases for unprojected VAFQMC[GHF]
as the gaps between several low-lying spin states are small, and therefore unconstrained variational ans\"atze can suffer from spin contamination.
As shown in \cref{fig:n2-fe2s2-optimization}(a) and (b), unprojected VAFQMC[GHF] failed to achieve chemical accuracy with both optimizers tested here, remaining several milli-Hartree above the references.
By contrast, SP-VAFQMC[UHF] consistently gives lower variational energy for both systems, leaving an error of nearly 1 mHa which is within chemical accuracy.

The corresponding $\langle \hat{S}^2\rangle$ results in \cref{fig:n2-fe2s2-optimization}(c) and (d) show the reason behind such improvement.
For unprojected VAFQMC[GHF], the spin contamination cannot be completely eliminated throughout the optimization, 
whereas SP-VAFQMC[UHF] exactly achieves the desired spin.
The contrast is especially highlighted in [2Fe-2S], where the $\langle\hat{S}^2\rangle$ residual remains as large as nearly 4, suggesting the presence of quintets or even higher spins in the obtained wavefunction.

\begin{figure}[htpb]
    \centering
    \includegraphics[width=\linewidth]{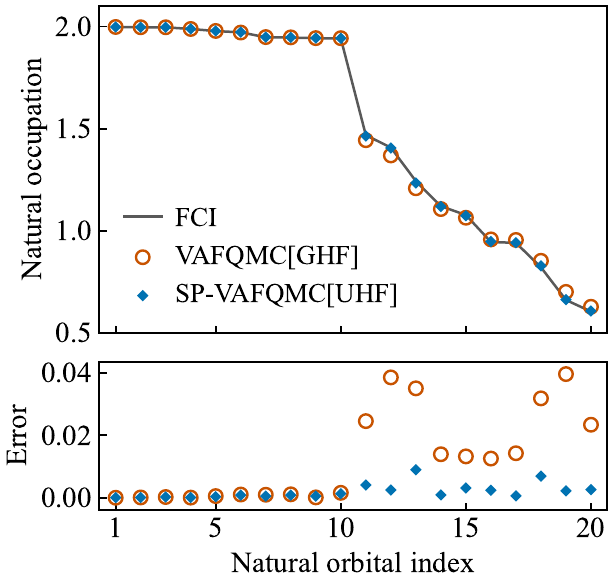}
    \caption{
    Natural occupations for the [2Fe-2S] cluster from VAFQMC[GHF] and SP-VAFQMC[UHF], in comparison with the FCI result as a reference.
    The occupations are the eigenvalues of the Hermitian part of the spatial one-particle reduced density matrix, ordered from largest to smallest.
    The upper panel shows the raw values while the lower panel shows the absolute error $|n_k-n_k^{\rm FCI}|$ at each rank $k$.
    }
    \label{fig:fe2s2-natural-occupations}
\end{figure}

Besides the energy, we also show that the spin projection gives a more accurate wavefunction by calculating the one-body reduced density matrix (1-RDM) to obtain the natural occupations.
As shown in \cref{fig:fe2s2-natural-occupations}, although both ans\"atze agree with the FCI reference for the nearly doubly occupied natural orbitals, the VAFQMC[GHF] prediction becomes sufficiently worse for the fractionally occupied ones, while SP-VAFQMC[UHF] remains consistently accurate, with the error for the worst one within 0.01.
These results show that the spin-projection improves both the energy and the wavefunction by restricting the variational landscape to the correct total-spin symmetry.

\begin{figure}[htpb]
    \centering
    \includegraphics[width=\linewidth]{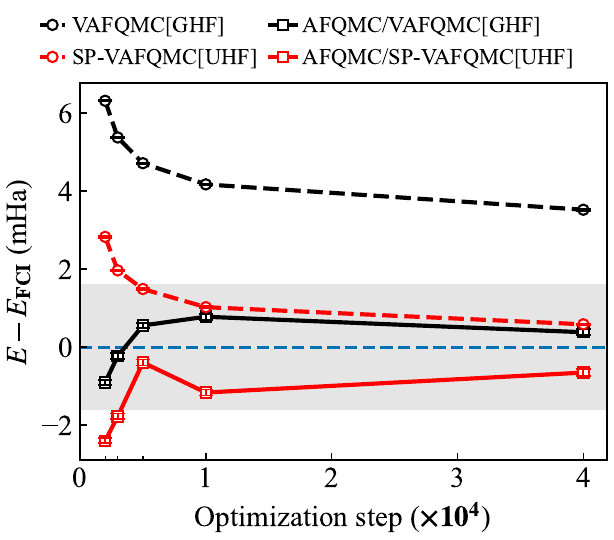}
    \caption{
    Convergence of AFQMC energies along the AdaBelief optimization for [2Fe-2S].
    Open circles joined by dashed lines show the variational energies during the optimization, estimated with frozen intermediate checkpoints. 
    Open squares joined by solid lines show AFQMC energies obtained with the corresponding trials.
    Shading marks energies within 1~kcal/mol of the FCI energy.
    }
    \label{fig:fe2s2-intermediate}
\end{figure}

We also test whether AFQMC can further improve the energy results for [2Fe-2S] as shown in \cref{fig:fe2s2-intermediate}.
Here the VAFQMC[GHF] and SP-VAFQMC[UHF] states at different optimization stages serve as the trial wavefunctions in the AFQMC calculations.
For VAFQMC[GHF], AFQMC sufficiently improves the energy estimate at every checkpoint tested and achieves chemical accuracy even at the earliest checkpoint (step 2000).
By contrast, for most SP-VAFQMC[UHF] checkpoints, the AFQMC and variational energy errors are nearly equal in magnitude but opposite in sign.
For both variational ans\"atze, we observe that improving the trial state does not always reduce the AFQMC energy error consistently; such a trend is also observed with coupled-cluster trials\cite{kjonstad2026phaseless,kjonstad2026systematic}.
In particular, for some specific trials, AFQMC can overcorrect the energy, yielding estimates below the reference, which is also reported for this cluster with other multideterminant trials in previous studies\cite{huang2024gpu,jiang2024ipie,jiang2026machine}.
Since our focus in this work is mainly on the variational ans\"atze, we leave a more thorough analysis of these AFQMC trends to future work.

\subsection{Application to the mixed-valence iron-sulfur cubane}

\begin{figure*}[htpb]
    \centering
    \includegraphics[width=\linewidth]{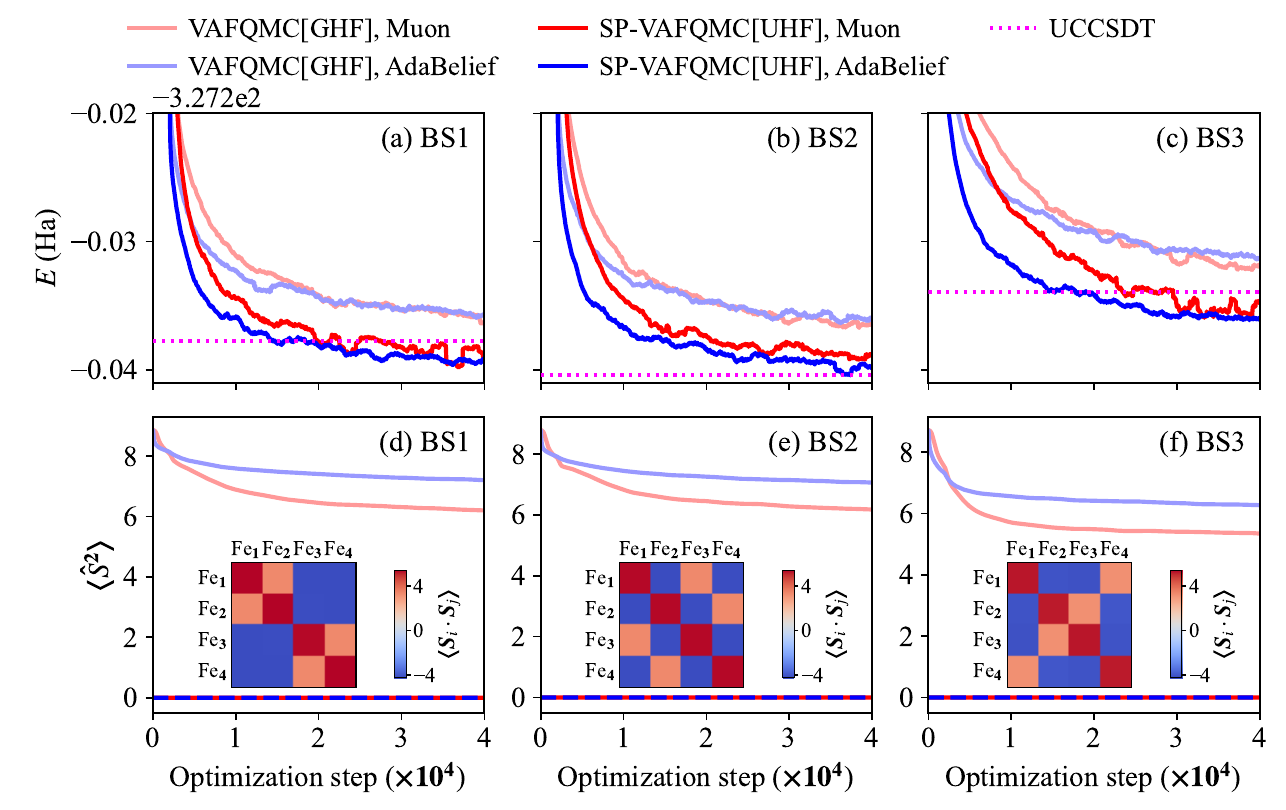}
    \caption{
    Optimization of the [4Fe-4S] cluster from three broken-symmetry starting determinants (BS1--BS3, from left to right).
    Panels (a)-(c) show the total energy and panels (d)-(f) show $\langle\hat S^2\rangle$.
    The dotted lines show the UCCSDT energies reported by Zhai et al.\cite{zhai2026classical}
    Both the energy and spin results are averaged over a rolling window of 2000 optimization steps for ease of visibility.
    The insets in (d)-(f) show the Fe-site spin correlations $\langle \hat{\bm{S}}_i\cdot\hat{\bm{S}}_j\rangle$ of the AdaBelief-optimized SP-VAFQMC[UHF] states, and the corresponding VAFQMC[GHF] maps are visually similar to those shown.
    }
    \label{fig:fe4s4-bs-optimization}
\end{figure*}

To verify whether such spin projection remains useful on more challenging systems, we further test SP-VAFQMC[UHF] on the active space model of the iron cubane\cite{Li2017LMO}, noted as [4Fe-4S]. 
The mixed-valence [4Fe-4S] has three low-lying spin isomers (BS1-BS3) that differ in how the four Fe spins are paired, with ferromagnetic coupling within each pair and antiferromagnetic coupling between the two pairs\cite{sharma2014low,Li2017LMO,zhai2026classical,danilov2026selecting}.
Here, we test all these three cases by initializing the unpropagated determinant $|\tilde{\Phi}_0\rangle$ to a determinant with the corresponding broken-symmetry spin pattern before the optimization. 
As shown in the upper panels of \cref{fig:fe4s4-bs-optimization}, SP-VAFQMC[UHF] gives consistently lower variational energy than VAFQMC[GHF] for all the three spin isomers, surpassing the spin-unrestricted coupled cluster with single, double, and triple excitations (UCCSDT)\cite{zhai2026classical} in accuracy for BS1 and BS3 and nearly matching it for BS2.
As for the parameter count, SP-VAFQMC[UHF] only contains 266,331 trainable parameters, which is reduced by over an order of magnitude relative to the UCCSDT count of more than 6,000,000.
Moreover, the spin projection eliminates the severe spin contamination in unprojected VAFQMC[GHF], which could be as large as 6 to 8 in $\langle\hat{S}^2\rangle$ residue; see the lower panels of \cref{fig:fe4s4-bs-optimization}.
These show the ability of spin projection to improve the energy and wavefunction for more complexly correlated systems.
We also calculate the inter-group spin correlation functions $\langle \hat{\bm{S}}_i\cdot\hat{\bm{S}}_j\rangle$ of the optimized SP-VAFQMC[UHF] states where the orbitals for each iron atom are treated as a group.
As shown in the insets of the lower panels, the spin correlation patterns after the optimization are consistent with the desired Fe spin pairing.

\begin{figure*}[htpb]
    \centering
    \includegraphics[width=\linewidth]{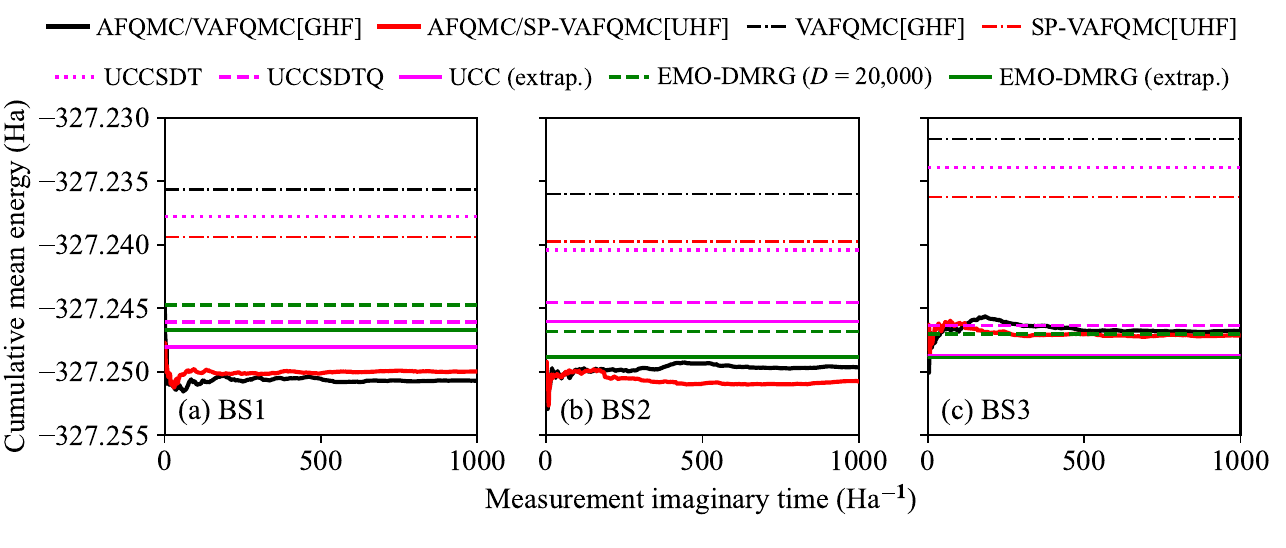}
    \caption{
    Phaseless AFQMC energies of the [4Fe-4S] cluster using VAFQMC[GHF] and SP-VAFQMC[UHF] trial states optimized with AdaBelief from (a) BS1, (b) BS2, and (c) BS3.
    The magenta and green lines show the UCC and EMO-DMRG energies reported by Zhai et al. as references respectively\cite{zhai2026classical}.
    Time zero marks the beginning of energy estimation, and the equilibration stage is not shown. 
    The solid curves show the cumulative mean energies over propagation time.
    The dashed--dotted lines mark the variational energies of the optimized VAFQMC[GHF] and SP-VAFQMC[UHF] trial states estimated from the frozen checkpoints, and the error bars are narrower than the lines and therefore not shown. In panel (c), the magenta solid line overlaps with the green solid one.
    }
    \label{fig:fe4s4-afvaf}
\end{figure*}

\begin{table*}[htbp]
    \centering
    \caption{Total energies (Ha) of the three [4Fe-4S] spin isomers by different methods.
    The UCC and EMO-DMRG energies are reported by Zhai et al.\cite{zhai2026classical}}
    \label{tab:fe4s4-energies}
    \small
    \begin{tabular}{l *{3}{D{.}{.}{10}}}
        \toprule
        Method & \multicolumn{1}{c}{BS1} & \multicolumn{1}{c}{BS2} & \multicolumn{1}{c}{BS3} \\
        \midrule
        VAFQMC[GHF]            & -327.235648(40) & -327.236025(41) & -327.231682(43) \\
        SP-VAFQMC[UHF]         & -327.239405(42) & -327.239755(42) & -327.236227(46) \\
        AFQMC/VAFQMC[GHF]      & -327.25071(12)  & -327.24966(13)  & -327.24678(12)  \\
        AFQMC/SP-VAFQMC[UHF]   & -327.24998(12)  & -327.25076(13)  & -327.24714(13)  \\
        \midrule
        UCCSDT\cite{zhai2026classical}                 & -327.237763 & -327.240411 & -327.233939 \\
        UCCSDTQ\cite{zhai2026classical}                & -327.246078 & -327.244556 & -327.246379 \\
        UCC (extrapolated)\cite{zhai2026classical}     & -327.248046 & -327.246022 & -327.248712 \\
        EMO-DMRG ($D=20{,}000$)\cite{zhai2026classical} & -327.244733 & -327.246852 & -327.247036 \\
        EMO-DMRG (extrapolated)\cite{zhai2026classical} & -327.246726 & -327.248835 & -327.248858 \\
        \bottomrule
    \end{tabular}
\end{table*}

The ground state energy of [4Fe-4S] is thoroughly reported by Zhai et al. including several high-level methods\cite{zhai2026classical},
in which we use the results by spin-unrestricted coupled cluster (UCC), density matrix renormalization group (DMRG)\cite{white1992density} with entanglement-minimized orbitals (EMOs)\cite{Li2025EMO}, and their extrapolations as references here; see \cref{fig:fe4s4-afvaf,tab:fe4s4-energies}.
For BS2, as the extrapolated UCC estimation is even higher than the variational EMO-DMRG result with bond dimension $D=20{,}000$, we regard the EMO-DMRG results as more reasonable references for BS2.
By comparison with these references, it is shown that
although the spin projection improves the variational energy of [4Fe-4S], the results are still several milli-Hartree above the lowest estimation as shown by the dashed-dotted lines in \cref{fig:fe4s4-afvaf}.
Therefore, we further refine the [4Fe-4S] VAFQMC results by AFQMC projection.
As shown by the black and red solid lines in \cref{fig:fe4s4-afvaf}, for each spin isomer, the AFQMC energies with both VAFQMC[GHF] and SP-VAFQMC[UHF] are close, lying about 10 mHa below the variational SP-VAFQMC[UHF] energy.
The AFQMC projection improves the BS3 results to make them approach the accuracy of
UCC with single, double, triple, and quadruple excitations (UCCSDTQ) and EMO-DMRG with $D=20{,}000$, while they are still higher than the extrapolated estimations.
However, for BS1 and BS2, AFQMC drives the energies below even the lowest extrapolated reference values.
Nevertheless, compared with the previously reported AFQMC/UHF and AFQMC/CC results\cite{danilov2026selecting,kjonstad2026phaseless}, the present AFQMC energies with VAFQMC trials show better overall agreement with the extrapolated EMO-DMRG values.
For each of the three spin isomers, most of these conventional AFQMC energies exceed their respective references by tens of mHa\cite{danilov2026selecting,kjonstad2026phaseless}.
\bibnote{
    Kjønstad et al. found that AFQMC/CC(UHF), which uses a CC trial to guide the walkers and a UHF trial to estimate the energy, could yield energies substantially closer to the reference values than those obtained with the consistent CC trial for both tasks.
    However, it remains unclear under what conditions this combination yields reliable energies.
    Therefore, we omit these estimates from the present comparison.
}

\begin{figure}[htpb]
    \centering
    \includegraphics[width=\linewidth]{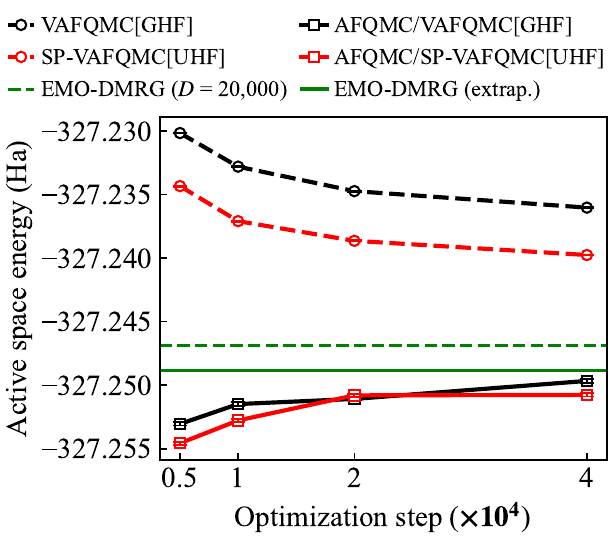}
    \caption{
    Convergence of AFQMC energies along the AdaBelief optimization for the BS2 spin isomer of [4Fe-4S].
    Open circles joined by dashed lines show the variational energies during the optimization, estimated with frozen intermediate checkpoints. 
    Open squares joined by solid lines show AFQMC energies obtained with the corresponding trials.
    The error bars are smaller than the markers.
    The green lines show the EMO-DMRG results reported by Zhai et al. as references\cite{zhai2026classical}.
    }
    \label{fig:fe4s4-bs2-checkpoints}
\end{figure}

To further investigate the sensitivity of the AFQMC energy to the quality of the trial wave function,
we take BS2 as an example to examine the AFQMC energies corresponding to VAFQMC checkpoints at different optimization stages in analogy to [2Fe-2S]; see \cref{fig:fe4s4-bs2-checkpoints}.
From step 5000 to step 40,000, both of the variational energies decrease about 4-5 mHa, while the corresponding AFQMC energies increase by a similar magnitude.
Such a trend suggests that a negative bias still remains in the AFQMC result obtained with the trial from optimization step 40,000, which is consistent with the comparison to the extrapolated EMO-DMRG reference.
Therefore, although AFQMC could further lower the VAFQMC variational energy which is not low enough for [4Fe-4S], the resulting energy is not restricted by the variational principle\cite{kjonstad2026phaseless} and may require a careful qualification, which is beyond the main scope of this work. 

\section{Conclusion}

We have introduced SP-VAFQMC by applying the spin projector to the conventional VAFQMC ansatz,
which enforces the total-spin symmetry while retaining the ansatz's strong expressibility.
In particular, we focused on the SP-VAFQMC[UHF] branch, where the spin projection can be exactly applied with only modest additional computational cost.
Compared with VAFQMC[GHF], the branch with the most flexibility in VAFQMC, 
SP-VAFQMC[UHF] uses roughly only half as many variational parameters at matched propagation depth and auxiliary-field count,
but gives consistently lower variational energies across all the systems and all the optimization schedules tested in this work.
The accuracy of the wavefunction is also improved, as demonstrated by the natural orbital occupation results for [2Fe-2S].
In the challenging [4Fe-4S] model, SP-VAFQMC[UHF] approaches or even exceeds the accuracy of UCCSDT for all three spin isomers while reducing the parameter count by over an order of magnitude.
However, errors of several milli-Hartree relative to the
high-level references still remain.
The phaseless AFQMC projection can improve the result for BS3, while it overdecreases the energies for BS1 and BS2.

Several directions still remain open for further exploration.
A central problem is to enhance the variational expressibility in an efficient way.
Although the energy estimate can be lowered by AFQMC projection, an accurate trial wavefunction is still desired to control the bias of AFQMC,
as shown by the [4Fe-4S] results in this work.
Using a weight function more flexible than a Gaussian, combining multiple initial determinants\cite{shang2026multireference}, or introducing expressive neural network architectures into the propagators\cite{chen2023hybrid} may all lower the variational energy,
but an essential problem is how to achieve the largest improvement at the lowest computational cost.
For all these possible variants, the spin projection framework here still applies as long as the ansatz is written as an integral over determinants.
Besides, the optimization framework for VAFQMC-like ans\"atze still leaves room for improvement, for example by using geometric information to find a better update direction\cite{sorella2001generalized} or by reducing the noise in the energy and gradient estimates\cite{Misery2026}.
Furthermore, the spin projection framework can be used in excited-state calculations, where one can target the desired states of a specified total spin by filtering out other spin sectors\cite{Li2017LMO,zhang2026spinadaptedexcited}.

\section*{Acknowledgment}
This work was supported by the Quantum Science and Technology-National Science and Technology Major Project (2023ZD0300200) and the Fundamental Research Funds for the Central Universities.

\ifincludeSI
\begin{suppinfo}
	The Supporting Information is available free of charge at
	\begin{quote}
		Computational details for variational optimizations and parameter settings for AFQMC/VAFQMC.
	\end{quote}
\end{suppinfo}
\fi

\section*{Data and Software Availability}
The data supporting the findings of this study are available within the article and Supplementary Information. Molecular-integral files for the iron-sulfur clusters are publicly available on Github\cite{linkToFCIDUMPfe2fe4}.
The implementation is available in the \textsc{PyNQS} code base at \url{https://github.com/Quantum-Chemistry-Group-BNU/PyNQS}. Example input files and scripts are available at \url{https://github.com/Lex-Y-Darkblade/SP-VAFQMC_examples}.



\bibliography{main}
\end{referencepart}

\ifincludeSI
\onecolumn
\setcounter{page}{1}
\renewcommand{\thepage}{S-\arabic{page}}
\setcounter{section}{0}
\setcounter{subsection}{0}
\setcounter{equation}{0}
\setcounter{figure}{0}
\setcounter{table}{0}
\setcounter{algorithm}{0}
\setcounter{secnumdepth}{3}
\renewcommand{\thesection}{S\arabic{section}}
\renewcommand{\thesubsection}{S\arabic{subsection}}
\renewcommand{\theequation}{S\arabic{equation}}
\renewcommand{\thefigure}{S\arabic{figure}}
\renewcommand{\thetable}{S\arabic{table}}
\renewcommand{\thealgorithm}{S\arabic{algorithm}}
\renewcommand{\theHsection}{SI.section.\arabic{section}}
\renewcommand{\theHsubsection}{SI.subsection.\arabic{section}.\arabic{subsection}}
\renewcommand{\theHsubsubsection}{SI.subsubsection.\arabic{section}.\arabic{subsection}.\arabic{subsubsection}}
\renewcommand{\theHequation}{SI.equation.\arabic{equation}}
\renewcommand{\theHfigure}{SI.figure.\arabic{figure}}
\renewcommand{\theHtable}{SI.table.\arabic{table}}

\begin{center}
  {\sffamily\bfseries\LARGE Supporting Information for\par}
  \medskip
  {\sffamily\bfseries\Large ``\ManuscriptTitle''\par}
\end{center}
\raggedbottom
\allowdisplaybreaks[4]

\begin{referencepart}{.SI}
\tableofcontents

\section{Computational Details for VAFQMC}
\label{sec:si-vafqmc}

\begin{table}[htpb]
    \centering
    \caption{Computational details for VAFQMC and SP-VAFQMC optimizations in this work.}
    \label{tab:vafqmc-settings}
    \small
    \begin{tabular}{@{}ll@{}}
        \toprule
        Parameter & Setting \\
        \midrule
        Working precision & float32 / complex64 \\
        Optimization updates & $40{,}000$ \\
        Samples per update & $10{,}240$ \\
        Optimizer & Muon / AdaBelief \\
        Initial learning rate ($\eta_0$) & $3\times10^{-4}$ \\
        Learning rate & $\eta_0/(1+t/5000)$ \\
        Gradient norm limit & 1.0 \\
        \bottomrule
    \end{tabular}
\end{table}

The detailed parameters for all the VAFQMC and SP-VAFQMC calculations in this work are listed in \cref{tab:vafqmc-settings}.
For each molecule, both VAFQMC and SP-VAFQMC started from the same self-consistent UHF determinant $|\tilde{\Phi}_0\rangle$.
In particular, for [4Fe-4S], we generated the BS1--BS3 guesses from the high-spin UHF density by interchanging the local $\alpha$ and $\beta$ blocks on a different pair of Fe sites for each spin isomer and then reconverged each solution at $M=0$.
For the single time slice in \cref{eq:wf-vafqmc}, the initial step sizes were $\tilde s_1=0.01$ and $\tilde t_0=\tilde t_1=0.005$.
Following Chen et al.\cite{chen2023hybrid}, we initialized $\tilde T_l$ and $\tilde L_{1\gamma}$ from the molecular Hamiltonian using mean-field subtraction and randomly perturbed their matrix elements.
We also applied their second-order Taylor approximation $e^{\mathbf A}\approx\mathbf I+\mathbf A+\tfrac{1}{2}\mathbf A^2$ to the exponential operators to avoid the cost of direct matrix exponentiation. We verified in some simple cases that this approximation had little effect on the variational energies.

\begin{table}[htpb]
    \centering
    \caption{HMC settings for variational optimizations in this work.}
    \label{tab:hmc-settings}
    \small
    \begin{tabular}{@{}ll@{}}
        \toprule
        Parameter & Setting \\
        \midrule
        Parallel HMC chains & $1024$ \\
        Initial burn-in per chain & 100 proposals \\
        Proposals per update & 30 per chain \\
        Sampling interval & 3 proposals \\
        Leapfrog steps per proposal & 3 \\
        Leapfrog step size & 0.333 \\
        \bottomrule
    \end{tabular}
\end{table}

We used Hamiltonian Monte Carlo (HMC)\cite{duane1987hybrid,chen2023hybrid} to sample auxiliary-field path pairs $(\bm x,\bm x')$.
For each proposal, we drew fresh Gaussian momenta and propagated the fields and momenta for several leapfrog steps in fictitious time before applying a single Metropolis test to the endpoint.
Detailed settings for HMC are listed in \cref{tab:hmc-settings}.

\section{Parameters for AFQMC/VAFQMC}

\begin{table}[htpb]
    \centering
    \caption{Phaseless AFQMC settings with VAFQMC[GHF] and SP-VAFQMC[UHF] trials.}
    \label{tab:afqmc-settings}
    \small
    \begin{tabular}{@{}lcc@{}}
        \toprule
        Parameter & [2Fe-2S] & [4Fe-4S] \\
        \midrule
        \multicolumn{3}{c}{General settings} \\
        Working precision & float32 / complex64 & float32 / complex64 \\
        Walkers & 512 & 512 \\
        HMC proposals per update & 2 & 2 \\
        Leapfrog steps per HMC proposal & 3 & 3 \\
        Leapfrog step size & $0.333$ & $0.333$ \\
        Reorthogonalization and resampling interval & 5 steps & 5 steps \\
        \addlinespace
        \multicolumn{3}{c}{Equilibration settings} \\
        Equilibration stage 1 (Ha$^{-1}$) & 200 & 500 \\
        Equilibration stage 2 (Ha$^{-1}$) & 100 & 200 \\
        \addlinespace
        \multicolumn{3}{c}{Measurement settings} \\
        Imaginary-time step $t$ (Ha$^{-1}$) & 0.005 & 0.0025 \\
        Sampled trial paths per walker ($P$) & 64 & 128 \\
        Blocks & $1000$ & $1000$ \\
        Propagation steps per block & 200 & 400 \\
        Block-end local-energy evaluations & 10 & 10 \\
        \bottomrule
    \end{tabular}
\end{table}

For the AFQMC/VAFQMC calculations in this work, we used the stochastic sampling approach of Xiao et al.\cite{xiao2025implementing} to obtain energy estimates,
which serve only as a supplement to our variational study of SP-VAFQMC.
For a detailed description of the algorithm, we refer interested readers to that work\cite{xiao2025implementing}.
Here we list the parameter settings used in this work in \Cref{tab:afqmc-settings}.
In particular, we equilibrated the walkers in two stages before production. The first stage used an imaginary-time step of $t=0.01\,\mathrm{Ha}^{-1}$ and $P=32$ sampled trial paths per walker, while the second used the production values of $t$ and $P$.

With an SP-VAFQMC[UHF] trial state, spin projection enters only through the weighted sum over spin rotations as in \cref{eq:sp-rotation-sums}.
We used this sum to evaluate the overlap and Hamiltonian matrix element between the trial state and each walker, as well as the one-body matrix elements that determine the force bias.







\PrintSIReferences
\end{referencepart}
\fi

\end{document}